\documentclass[a4paper,fleqn]{cas-dc}
\usepackage[numbers,sort&compress]{natbib}
\usepackage{etoolbox}



\ExplSyntaxOn
\cs_set:Npn \__first_footerline:
{
  \group_begin:
  \small
  \sffamily
  \ifnum\theblind>0\relax
  \else
	\__short_authors:
  \fi
  \group_end:
}

\keys_define:nn { cas / fig }
{
  unknown .code:n =
    {
      \tl_set:Nx \l_fig_pos_tl { \l_keys_key_str }
      \tl_if_empty:NT \l_fig_pos_tl { \tl_set:Nn \l_fig_pos_tl { !htbp } }
    }
}
\ExplSyntaxOff

\usepackage{amsmath}
\usepackage{graphicx}
\usepackage{hyperref}
\usepackage{natbib}
\usepackage{url}

\begin{document}
\let\WriteBookmarks\relax
\def\floatpagepagefraction{1}
\def\textpagefraction{.001}

\shorttitle{Raytrax: A Python Package for ECRH Ray Tracing}
\shortauthors{David M. Straub et~al.}

\title[mode=title]{Raytrax – A Python Package for ECRH Ray Tracing Based on JAX}

\author[1]{David M. Straub}[orcid=0000-0001-5762-7339]\cormark[1]
\ead{david.straub@hm.edu}
\author[2]{Pavel Aleynikov}[orcid=0009-0002-3037-3679]\author[2]{Nikolai Marushchenko}[orcid=0000-0002-5110-9343]\author[3]{Philipp Jurašić}[orcid=0009-0004-5802-8898]
\affiliation[1]{organization={Munich University of Applied Sciences HM},
            addressline={Dachauer Str. 98b},
            city={Munich},
            postcode={80335},
            country={Germany}}
\affiliation[2]{organization={Max Planck Institute for Plasma Physics},
            addressline={Wendelsteinstraße 1},
            city={Greifswald},
            postcode={17491},
            country={Germany}}
\affiliation[3]{organization={Proxima Fusion GmbH},
            addressline={Flößergasse 2},
            city={Munich},
            postcode={81369},
            country={Germany}}

\cortext[1]{Corresponding author}

\begin{abstract}
Raytrax is an open-source Python package for simulating electron cyclotron resonance heating (ECRH) of magnetic confinement fusion plasmas in the geometric optics approximation. It solves the ray tracing equations for a cold plasma Hamiltonian that follows a specified launch mode from vacuum through a cutoff or a fold of the dispersion surface, and computes the absorption coefficient along the ray using the fully relativistic dielectric tensor. Raytrax is based on JAX, so the entire calculation, from the interpolation of the magnetic equilibrium to the radial power deposition profile, can be JIT-compiled and differentiated automatically. This makes it possible to compute gradients of the deposition with respect to beam parameters, e.g. for gradient-based optimization of launch positions and angles in stellarator or tokamak design studies. Magnetic configurations can be loaded from VMEC equilibria. We describe the approach and the interface of the code and present a statistical validation against the established ray tracing code Travis for the Wendelstein 7-X (W7-X) stellarator, based on 2000 randomly sampled scenarios, covering ray trajectories as well as absorption at the fundamental and second harmonic in O and X mode.
\end{abstract}

\maketitle

\section{Introduction}\label{sec:intro}

Simulating the energy deposition of microwave beams used for electron cyclotron resonance heating (ECRH) of magnetic confinement fusion plasmas can be done efficiently in the geometric optics (GO) approximation, which is valid if the inhomogeneity scale of the plasma is large compared to the wavelength of the beam \citep{bornatici1983}. The deposition simulation requires two steps: the solution of the Hamiltonian ray tracing equations, which determine the trajectory of a single ray, and the computation of the electron cyclotron absorption coefficient along this path.

Several codes exist that perform this calculation \citep{kritz1982toray, poli2001torbeam, farina2007gray, marushchenko2014travis}, among them Travis, which is widely used for stellarators and in particular for Wendelstein 7-X (W7-X). The design of future stellarators increasingly relies on automated workflows, in which many candidate configurations are generated and assessed without manual intervention, and in which the plasma equilibrium and the engineering components are optimized together. For ECRH, this means that the heating performance of each candidate has to be evaluated, and the position and orientation of the launchers have to be adapted along with the rest of the design. Such optimizations benefit greatly from derivatives of the results with respect to the inputs, which allow the use of gradient-based methods, but which existing ray tracing codes do not provide.

Raytrax was developed for this use case. It is a Python package implemented in JAX \citep{jax2018github}, which provides just-in-time (JIT) compilation to CPU or GPU and automatic differentiation (AD). All steps of the calculation that depend on the beam and plasma parameters are written such that they can be compiled and differentiated, including the ODE solver, the interpolation of the magnetic equilibrium, the absorption coefficient, and the binning of the deposited power onto a radial grid. Python has become the common language of equilibrium and optimization codes, and the implementation in a high-level language keeps the code readable and easy to extend, while JIT compilation makes it possible to reach speeds comparable to compiled codes. Raytrax is part of a growing ecosystem of JAX-based codes for fusion research, such as the stellarator equilibrium and optimization code DESC \citep{dudt2020desc}, the tokamak transport simulator TORAX \citep{citrin2024torax}, the MHD equilibrium solver MRX, which does not assume nested flux surfaces \citep{blickhan2025mrx}, the GPU-accelerated drift-kinetic neoclassical solver yancc \citep{conlin2026yancc}, and codes for coil optimization and particle tracing \citep{jorge2026essos}. In principle, such codes can be combined into workflows that are differentiable from end to end. Physics-wise, Raytrax closely follows the approach of Travis, which also serves as the reference for its validation.

The next section describes the interface of the code together with the underlying approach. It is followed by the comparison with Travis, a discussion of the current performance, and a summary and outlook.

\section{Implementation and Usage}\label{sec:impl}

Raytrax \citep{straub2026raytrax} can be installed from PyPI with \texttt{pip install raytrax}. All results in this paper were obtained with version 1.0.0. Its documentation, including a getting-started guide, background on the theory, and an API reference, is available at \href{https://proximafusion.github.io/raytrax/}{https://proximafusion.github.io/raytrax/}.

Raytrax's interface follows a functional paradigm, where computations are encapsulated in functions, while inputs and outputs use standard Python data classes as data containers. The core of this interface is the function \texttt{trace}. It solves the ray tracing equations for a single GO ray. It takes three arguments that group the inputs required for the tracing into three Python objects:

\begin{enumerate}
\item The \textit{magnetic configuration} encodes the values of the magnetic field $\boldsymbol{B}$ and the effective minor radius $\rho$, the square root of the normalized toroidal flux, on a cylindrical grid, and the volume derivative $dV/d\rho$ (required for the radial deposition calculation) on a grid in $\rho$.
\item The \textit{radial profiles} are discretized values of the electron density and temperature as functions of $\rho$.
\item A \textit{beam} object contains all properties of the initial ray: its starting location and direction, frequency, power, and wave mode (ordinary, O, or extraordinary, X).
\end{enumerate}

Additionally, an optional \textit{tracer settings} object can be passed that allows changing the tracer options, such as ODE solver accuracy settings, from their defaults.

In its current version, Raytrax represents a beam by a single ray, computes the absorbed power but not the driven current, and reads magnetic equilibria in VMEC format only. These limitations are discussed in the outlook at the end of this paper.

\subsection{Loading a magnetic configuration}

The magnetic configuration is a data container holding arrays for $\rho$ and $\boldsymbol{B}$ on the cylindrical grid and for $dV/d\rho$ on a one-dimensional grid in $\rho$. In actual ECRH simulations, these arrays are obtained from a magnetohydrodynamic (MHD) equilibrium. The current version of Raytrax supports obtaining the configuration from a stellarator MHD equilibrium in VMEC format \citep{hirshman1983} via the VMEC++ library \citep{Proxima_Fusion_GmbH_VMEC_2025, schilling2026numericsvmec}. Support for other tokamak and stellarator equilibrium formats is planned for the future.

The rationale for pre-computing the values of the aforementioned quantities on a cylindrical grid is that the ray tracing equations are formulated in Cartesian coordinates, while the MHD equilibrium describes the geometric mapping $\boldsymbol{\Gamma}(\rho, \theta, \varphi)$ from flux coordinates to Cartesian coordinates, given as a Fourier expansion in the poloidal and toroidal angles $\theta$ and $\varphi$. Evaluating $\boldsymbol{\Gamma}$ is cheap, but its inverse has no closed form: the flux coordinates of a given Cartesian point have to be found by numerical root finding. Repeated at every evaluation during tracing, this root finding would dominate the run time. Instead, Raytrax pre-computes the inversion once per equilibrium on a cylindrical grid and interpolates the results during tracing.

The pre-computation exploits stellarator symmetry by limiting $\varphi$ to a half period. In each toroidal plane of the cylindrical grid, $\boldsymbol{\Gamma}$ reduces to a mapping $(\rho, \theta) \mapsto (R, Z)$, which is inverted at every grid node by Newton's method, using the \texttt{optimistix} package \citep{rader2024optimistix}, starting from the nearest point of a coarse grid in $(\rho, \theta)$. Within a plane, the Fourier series of $R$ and $Z$ reduce to series in $\theta$ alone, whose coefficients are interpolated in $\rho$, which keeps each Newton step cheap. The values of $\rho$ and $\boldsymbol{B}$ at the grid nodes are then exact up to the radial interpolation of the Fourier coefficients, so the interpolation error during tracing is dominated by that of the cylindrical grid.

During tracing, $\boldsymbol{B}$ and $\rho^2$ are interpolated with Catmull-Rom splines, piecewise cubic interpolants with continuous first derivatives, evaluated from the $4 \times 4 \times 4$ nearest grid nodes. The continuous first derivatives make the right-hand side of the ray tracing equations, which contains the gradients of $\boldsymbol{B}$ and $\rho$, continuous. Interpolating $\rho^2$ instead of $\rho$ avoids the cusp of $\rho$ at the magnetic axis. At the ends of the half period, the interpolation stencil is completed with the grid planes mapped by stellarator symmetry, so the derivatives are continuous there as well.

To trace rays from outside the plasma, the grid extends beyond the last closed flux surface up to $\rho = 1.2$. There, each Fourier coefficient of $R$ and $Z$ is continued linearly with its radial slope at $\rho = 1$, so the geometry is continuously differentiable across the boundary, while $\boldsymbol{B}$ is held at its value on the boundary. Finally, $dV/d\rho$ is computed on a one-dimensional grid in $\rho$ from the $(0,0)$ Fourier component $g_{00}$ of the Jacobian of the VMEC coordinates, using $dV/d\rho = 2\rho\,(2\pi)^2 |g_{00}|$, since the radial coordinate of VMEC is the normalized toroidal flux $\rho^2$.

In practice, a magnetic configuration object as required for the tracing calculation can be instantiated from a VMEC++ \texttt{wout} file, using default settings for the grid resolutions, with

\begin{verbatim}
import vmecpp
from raytrax import MagneticConfiguration

wout = vmecpp.VmecWOut.from_wout_file("wout.nc")
mc = MagneticConfiguration.from_vmec_wout(wout)
\end{verbatim}

This call executes the pre-computation described above and stores the result in the magnetic configuration container instance \texttt{mc}.

\subsection{Defining density and temperature profiles}

Since the magnetic configuration grid already encodes $\rho$ as a function of cylindrical coordinates $(R, \varphi, Z)$, it suffices to provide the radial temperature and density profiles as one-dimensional arrays on a grid in $\rho$. \texttt{RadialProfiles} is thus simply a dataclass that
expects one-dimensional grids for $\rho$, $T_e$, and $n_e$ in the form of JAX arrays, e.g.

\begin{verbatim}
import raytrax, jax.numpy as jnp

rho = jnp.linspace(0, 1, 40)
n_e = 1.0 * (1 - rho**2)
T_e = 2.0 * (1 - rho**1.5)
profiles = raytrax.RadialProfiles(
    rho=rho,
    electron_density=n_e,
    electron_temperature=T_e
)
\end{verbatim}

Here, the density is given in units of $10^{20}\,\mathrm{m}^{ -3}$ and the temperature in keV. Between the grid points, the temperature is interpolated with a shape-preserving cubic spline, using the \texttt{interpax} package \citep{conlin2023interpax}. The density is interpolated with a shape-preserving piecewise cubic whose second derivative is continuous as well, except in intervals where this would make it non-monotonic. The second derivative of the density enters the derivatives of a ray with respect to its launch parameters.

\subsection{Ray tracing}

For the trajectory calculation, Raytrax solves the ray tracing equations in the cold plasma approximation,
\begin{equation}
\label{eq:rays}
\frac{d\boldsymbol{r}}{dt} = \frac{\partial \mathcal{H}}{\partial \boldsymbol{n}}, \qquad \frac{d\boldsymbol{n}}{dt} = -\frac{\partial \mathcal{H}}{\partial \boldsymbol{r}}, \qquad \frac{ds}{dt} = \left|\frac{\partial \mathcal{H}}{\partial \boldsymbol{n}}\right|,
\end{equation}
where $\boldsymbol{r}$ is the ray position, $\boldsymbol{n}=\boldsymbol{k}c/\omega$ is the refractive index vector, $t$ parametrizes the Hamiltonian flow and $s$ is the distance along the ray. We take $\mathcal H$ to be the determinant of the cold wave matrix, normalized to recover $n^2 -1$ in vacuum and the first-order density dependence of the chosen O or X mode at the plasma edge. See Appendix~A for the derivation.

A finite density at the prescribed boundary would introduce a refractive-index jump. Raytrax joins the boundary profile smoothly to vacuum over $\Delta\rho=0.02$ with a ramp that is interpolated as part of the same piecewise cubic, so that refraction takes place across a resolved density gradient. A trial step can span this layer while undersampling the gradient. The step controller therefore monitors the change $\Delta\mathcal H$ across each trial step. At fixed position and wave vector, this change corresponds, to first order, to a fractional frequency mismatch
\begin{equation}
\frac{|\delta\omega|}{\omega}
\simeq
\frac{|\Delta\mathcal H|}
     {|\omega(\partial\mathcal H/\partial\omega)_{\boldsymbol r,\boldsymbol k}|}.
\end{equation}
The controller includes this estimate in its local error criterion.

The equation relating the optical depth $\tau$ and the absorption coefficient $\alpha$,
\begin{equation}
\frac{d\tau}{dt} = \alpha\,\frac{ds}{dt},
\end{equation}
is combined with (\ref{eq:rays}) to form the ODE system, together with the electron density integrated along the ray, which detects where the ray leaves the plasma. The system is solved using the \texttt{diffrax} package \citep{kidger2022neural}, which is based on JAX and fully supports JIT compilation and AD.

Integration is stopped early via \texttt{diffrax}'s event handling once the ray leaves the plasma, is effectively fully absorbed, approaches the upper-hybrid resonance, where the cold refractive index diverges, exits a bounding computational domain, or reaches a maximum arc length, avoiding unnecessary integration steps.

\subsection{Absorption}

For the absorption coefficient, Raytrax closely follows the physics approach of Travis \citep{marushchenko2014travis}. The absorption coefficient can be expressed as
\begin{equation}
\label{eq:alpha}
\alpha = \frac{\omega}{c}\,\frac{\hat{\boldsymbol{e}}^* \cdot \boldsymbol{\varepsilon}_r^A \cdot \hat{\boldsymbol{e}}}{|\boldsymbol{F}|}, \qquad \boldsymbol{F} = -\frac{1}{2}\frac{\partial}{\partial\boldsymbol{n}}\mathrm{Re}\left(\hat{\boldsymbol{e}}^* \cdot \boldsymbol{\mathsf{D}}^H \cdot \hat{\boldsymbol{e}}\right),
\end{equation}
where $\hat{\boldsymbol{e}}$ is the polarization vector of the wave, $\boldsymbol{\varepsilon}_r^A$ is the anti-Hermitian part of the relativistic dielectric tensor, $\boldsymbol{\mathsf{D}}^H$ is the Hermitian part of the dispersion tensor, and $\boldsymbol{F}$ is the power flux vector, which is proportional to the Poynting flux.

Currently, Raytrax computes $\boldsymbol{F}$ in the cold plasma approximation, for consistency with the trajectory calculation -- this applies to both the polarization vector and the dispersion tensor in $\boldsymbol{F}$. This approximation is expected to be least accurate at the fundamental harmonic, in particular for X mode, where the thermal corrections to the Hermitian part of the dielectric tensor are largest. A power flux based on the weakly relativistic tensor is implemented as well, but not used by default, since its evaluation is numerically unstable for nearly perpendicular propagation, $|n_\parallel| \lesssim 0.02$, where $n_\parallel$ is the component of $\boldsymbol{n}$ along $\boldsymbol{B}$.

For the anti-Hermitian part $\boldsymbol{\varepsilon}_r^A$ in the numerator, Raytrax uses the fully relativistic dielectric tensor, computed via the momentum-space resonance integral of Bornatici et al. \citep{bornatici1983}, rather than the weakly relativistic tensor. The polarization vector $\hat{\boldsymbol{e}}$ contracted with it is computed from the weakly relativistic dielectric tensor \citep{krivenski1983}, since the absorption is sensitive to thermal corrections of the polarization close to the resonance, e.g. for X mode at the fundamental harmonic. The polarization vectors in the numerator and in $\boldsymbol{F}$ therefore differ.

\subsection{Differentiation}

Since \texttt{trace} is composed of JAX operations only, it can be combined with JAX's function transformations. For instance, the gradient of the absorbed power fraction with respect to the launch direction is obtained with

\begin{verbatim}
import jax

def absorbed_fraction(direction):
    beam = raytrax.Beam(
        position=position, direction=direction,
        frequency=140e9, mode="O", power=1e6
    )
    result = raytrax.trace(mc, profiles, beam)
    return result.absorbed_power_fraction

grad = jax.grad(absorbed_fraction)(direction)
\end{verbatim}

The arrays along the ray returned by \texttt{trace} have a fixed length and are padded after the end of the ray, as required for JIT compilation and AD; for inspecting a single trace, the method \texttt{trimmed} of the result removes the padding. The same approach can be used for any scalar function of the result, e.g. a measure of the deposition location, and with respect to any of the continuous inputs, such as the frequency or the plasma profiles.

As a check, we computed the gradient of the deposition centroid $\langle\rho\rangle$, the mean of $\rho$ weighted with the absorbed power, with respect to the three components of the launch direction for the central ray of Figure~\ref{fig:visualization-2d}. Computed at the default tolerances, it agrees with the gradient at tightened tolerances ($\mathrm{rtol} = 10^{ -9}$) to within 0.4 \% of its largest component.

\subsection{Mathematical functions}

Raytrax provides efficient JAX implementations of the special functions needed for the absorption calculation, all of which can be differentiated automatically: the Bessel functions $J_n$ and $K_\nu$, the Faddeeva function $w(z)$, and the Shkarofsky functions of the weakly relativistic dielectric tensor \citep{krivenski1983}. The Faddeeva function, which is evaluated most often, is computed as a single polynomial evaluated with Horner's method, from Weideman's rational approximation \citep{weideman1994}, a polynomial of degree 40 in $(L + iz)/(L - iz)$ with a fixed length scale $L$. The Bessel function $J_n$ is computed from the first 24 terms of its power series in $(z/2)^2$ up to $z = \max(8, n)$ and, above, from a Chebyshev approximation of the amplitude and phase of its asymptotic expansion, followed by an upward recurrence in $n$. The Bessel function $K_\nu$ uses a power series for small and an asymptotic expansion for large arguments, and the Shkarofsky functions are obtained from $w$ by an upward recurrence. Where the recurrence is ill-conditioned, it is replaced by a series expansion for small $n_\parallel$ and by a downward recurrence far from the resonance. The orders are chosen conservatively, such that the relative error in the parameter ranges of interest is about 10\textsuperscript{-14}, which was checked against extended-precision references computed with mpmath \citep{mpmath}; all functions are unit tested against SciPy \citep{virtanen2020scipy}. The high order of the approximation of $w$ is required for the Shkarofsky functions, because the recurrence amplifies errors in $w$ by up to four orders of magnitude.

\subsection{Visualization}

Raytrax provides plotting utilities for common visualization tasks, based on Matplotlib \citep{hunter2007matplotlib}. These include one-dimensional plots of radial profiles and power deposition, two-dimensional plots of scalar quantities such as $|\boldsymbol{B}|$ or $n_e$ on a poloidal cross-section, and, based on PyVista \citep{sullivan2019pyvista}, three-dimensional plots of flux surfaces, the resonance surface $|\boldsymbol{B}|=\mathrm{const.}$, and ray trajectories.

\begin{figure*}[!htbp]
\centering
\includegraphics[width=1\linewidth]{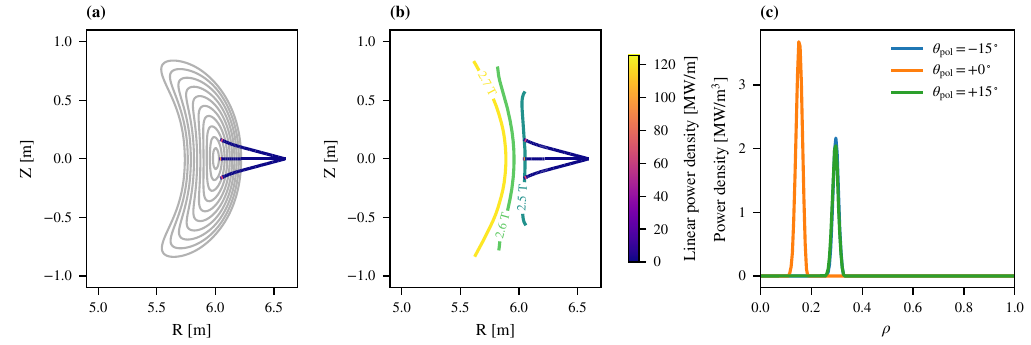}
\caption[]{Example visualizations for three beams launched with different poloidal angles $\theta_\mathrm{pol}$: (a) ray trajectories, colored by the linear power density, on a poloidal cross-section with contours of $\rho$, (b) the same with contours of $|\boldsymbol{B}|$, (c) radial profiles of the deposited power density.}
\label{fig:visualization-2d}
\end{figure*}

\begin{figure}[!htbp]
\centering
\includegraphics[width=0.55\linewidth]{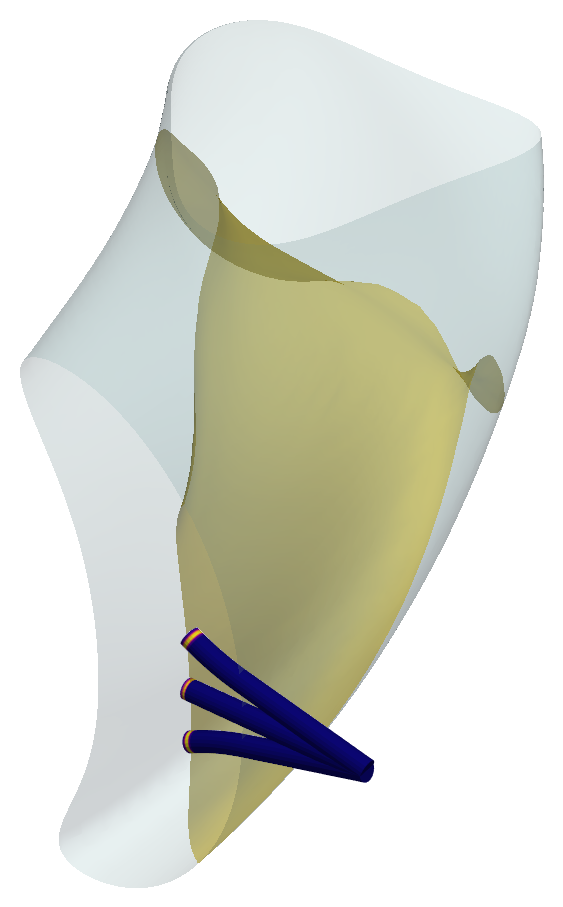}
\caption[]{Three-dimensional view of the beams from Figure~\ref{fig:visualization-2d}, together with the last closed flux surface (gray) and the second-harmonic resonance surface $|\boldsymbol{B}| = 2.5\,\mathrm{T}$ (yellow) in one half-period of W7-X.}
\label{fig:visualization-3d}
\end{figure}

Figure~\ref{fig:visualization-2d} and Figure~\ref{fig:visualization-3d} show examples for three beams in X mode at the second harmonic (X2) at $140\,\mathrm{GHz}$, launched from the same antenna in W7-X with different poloidal angles. All panels are produced with the plotting functions of Raytrax, with minor adjustments of the axis limits and labels.

\section{Validation}\label{sec:validation}

Raytrax has been validated against Travis (release 13.3.1), using the W7-X standard configuration equilibrium, and its absorption calculation additionally against analytic optical depths. Since deviations in the final result can stem both from the ray trajectory and from the absorption coefficient, the comparison is split into two steps. In the first step, only the trajectories are compared, in a setting where absorption is negligible. In the second step, the full calculation including absorption is compared. In both steps, the two codes trace rays on the cold plasma dispersion surface. The comparison therefore tests the implementation, but not how well cold plasma trajectories describe a given scenario. Their accuracy is expected to be lowest at the fundamental harmonic, for nearly perpendicular propagation, at high electron temperature, and close to cutoffs; quantifying its range of validity is left for future work.

The inputs for the comparison are sampled randomly. The launch position is drawn from a region outside the plasma ($6.25\,\mathrm{m} < R < 7\,\mathrm{m}$, $|Z| < 0.6\,\mathrm{m}$, arbitrary toroidal angle), and the launch direction points towards a random target point inside the plasma with $\rho < 0.85$. The electron density and temperature profiles use Travis's analytic profile shape with random central values (0.05 to $0.8 \times 10^{20}\,\mathrm{m}^{ -3}$ and 1 to $10\,\mathrm{keV}$, respectively) and random shape parameters. Combinations of mode, frequency, and central density that would lead to a cutoff in the plasma are rejected. Appendix~B examines two reflecting rays separately.

To compare the two codes, quantities along the Raytrax ray are interpolated to the arc-length points of the Travis ray inside the plasma. In addition, the plasma quantities ($\rho$, $\boldsymbol{B}$, $n_e$, $T_e$) are evaluated with Raytrax's interpolators directly at the Travis ray positions. This allows separating deviations due to the equilibrium interpolation from deviations of the trajectory itself.

\subsection{Trajectories}

For the trajectory comparison, the magnetic field is scaled to $B_0 = 3\,\mathrm{T}$ on axis and the frequency is drawn between 10 \% and 85 \% of the minimum electron cyclotron frequency in the plasma, such that there is no resonance and absorption is negligible. The scan consists of 1000 samples, of which about 98 \% completed successfully in both codes.

\begin{figure*}[!htbp]
\centering
\includegraphics[width=1\linewidth]{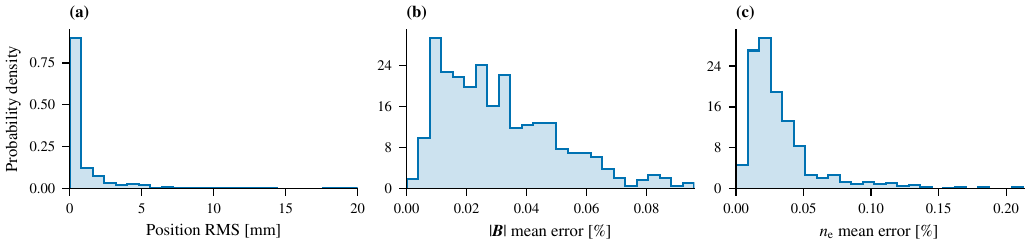}
\caption[]{Distributions of the deviation between Raytrax and Travis in the trajectory comparison: (a) RMS distance between the ray positions, (b) mean relative error of $|\boldsymbol{B}|$ and (c) of $n_e$ at the Travis ray positions.}
\label{fig:validation-trajectory}
\end{figure*}

Figure~\ref{fig:validation-trajectory} shows the distribution of the deviations. For each ray, we compute the root-mean-square (RMS) distance between the Raytrax and Travis positions at matching arc lengths inside the plasma. The median across the rays completed by both codes is about $0.3\,\mathrm{mm}$. At the Travis positions, the median mean relative error is about 0.03 \% for both $|\boldsymbol{B}|$ and $n_e$, and the median RMS deviations of $\rho$ and of the direction of $\boldsymbol{B}$ are about $2 \times 10^{ -4}$ and $0.03^\circ$, respectively. The distribution of the position deviation has a long tail, exceeding $1.2\,\mathrm{cm}$ for the 5 \% of rays with the largest deviations. The tail is caused by rays grazing the plasma edge or passing close to a cutoff, where the trajectory is very sensitive to small differences in the inputs, which are amplified along the path.

Like Raytrax, Travis evaluates the equilibrium on a precomputed mesh; the comparisons in this section use a Travis mesh spacing of $5\,\mathrm{mm}$ and $0.5^\circ$. Tighter ODE solver tolerances in either code and a finer grid in Raytrax change the median RMS distance between the trajectories by less than 5 \%, so the agreement does not depend on these numerical settings.

\subsection{Absorption}

For the absorption comparison, the magnetic field is scaled to $B_0 = 2.5\,\mathrm{T}$ on axis, which places the second-harmonic resonance at $140\,\mathrm{GHz}$. The samples cycle through the four combinations of mode and harmonic, X1, O1, X2, and O2. For the $n$-th harmonic, the frequency is drawn between $0.92\, n f_{c}(B_\mathrm{min})$ and $1.03\, n f_{c}(B_\mathrm{max})$, where $f_c$ is the electron cyclotron frequency and $B_\mathrm{min}$, $B_\mathrm{max}$ are the minimum and maximum field strength in the plasma. This amounts to roughly 50 to $85\,\mathrm{GHz}$ for the fundamental and 105 to $165\,\mathrm{GHz}$ for the second harmonic, such that only the intended resonance can be present in the plasma. Of 1000 samples, slightly more than half are retained for the comparison. The remaining ones either failed in one of the codes, did not reach the resonance, or had an optical depth below 0.05 in Travis, where relative deviations are not meaningful.

\begin{figure}[!htbp]
\centering
\includegraphics[width=1\linewidth]{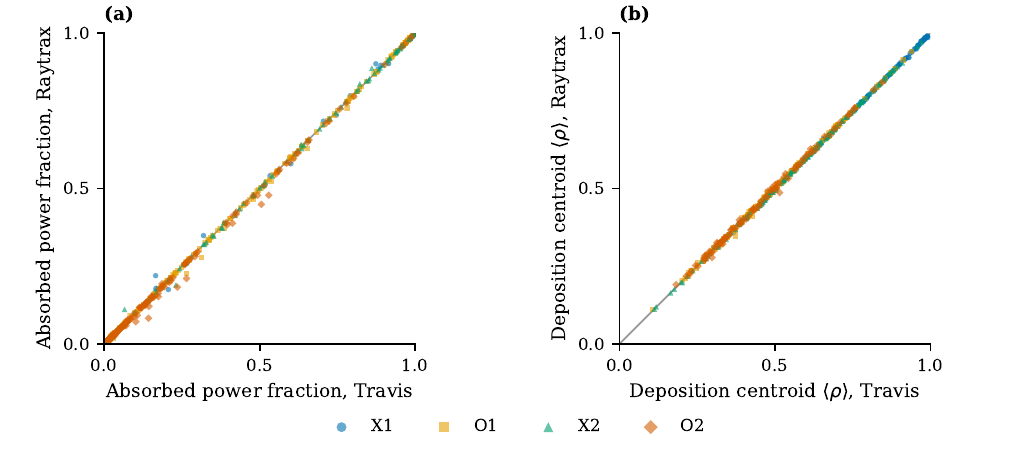}
\caption[]{Comparison of Raytrax and Travis in the absorption scan, for the four combinations of mode and harmonic: (a) absorbed power fraction $1 - e^{ -\tau}$ for all 912 rays that reach the resonance, (b) deposition centroid $\langle\rho\rangle$, computed for both codes from $\rho$ and $\tau$ along the ray, for the 553 rays with an optical depth of at least 0.05 in Travis. The gray line marks perfect agreement.}
\label{fig:validation-absorption}
\end{figure}

The results are shown in Figure~\ref{fig:validation-absorption}. The median relative error of the final optical depth is about 0.4 \% for O1, 2 \% for O2 and X2, and 26 \% for X1. The larger X1 deviation has no practical effect, since the optical depth is typically well above unity for X1: about 80 \% of the X1 rays included in these statistics are fully absorbed in both codes. Raytrax stops tracing once 99.9 \% of the power is absorbed, i.e. at $\tau = \ln 1000 \approx 6.9$, while Travis continues, so the final optical depths of such rays are not comparable. For the rays with $\tau < 6.9$ in both codes, the median relative error is 3 \% for X1 and 0.5 \% for X2. The median relative error of the absorbed power is about 0.1 \% for X1, O1, and X2, and 1.5 \% for O2. The location of the power deposition, which is the most relevant result in practice, agrees well for all four cases: the median difference of the deposition centroid $\langle\rho\rangle$ is at most 0.003, and the 90th percentile about 0.01. For all rays excluded from the statistics because of a small optical depth in Travis, Raytrax also predicts less than 10 \% absorption.

In this setup, both codes evaluate the power flux in the denominator of (\ref{eq:alpha}) with the cold dielectric tensor. Evaluating the Raytrax absorption coefficient with the magnetic field, plasma parameters, and refractive index of the Travis ray and integrating it along that ray reproduces the Travis optical depth with a median deviation of about 0.1 \% or less for X1, O1, and X2, and 1.3 \% for O2, so the remaining deviations of the optical depth stem from small differences of the trajectories and of the interpolated equilibrium rather than from the absorption calculation. For O2, these differences have a larger effect, since its absorption coefficient is very sensitive to the perpendicular refractive index.

\begin{figure}[!htbp]
\centering
\includegraphics[width=1\linewidth]{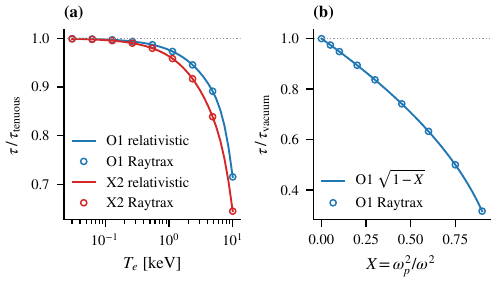}
\caption[]{Optical depth for perpendicular propagation in a tokamak with $B \propto 1/R$: (a) O1 and X2 optical depth relative to the tenuous-plasma formula as a function of electron temperature, compared with the fully relativistic result (lines, RMS deviation $8 \times 10^{ -6}$), (b) O1 optical depth relative to its vacuum value as a function of density, compared with $(1 - X)^{1/2}$ (RMS deviation $1 \times 10^{ -4}$).}
\label{fig:analytic-absorption}
\end{figure}

Independently of Travis, the absorption calculation can be checked against closed-form optical depths for propagation perpendicular to $\boldsymbol{B}$, $n_\parallel = 0$. In a tenuous, weakly relativistic plasma with a magnetic field varying over the length $L_B = B/|dB/ds|$, the optical depths of the O mode at the fundamental and the X mode at the second harmonic are \citep{bornatici1983}
\begin{equation}
\tau_{O1} = \frac{\pi}{2} \frac{\omega_p^2}{\omega c} L_B \frac{T_e}{m_e c^2}, \qquad \tau_{X2} = 2\pi \frac{\omega_p^2}{\omega c} L_B \frac{T_e}{m_e c^2},
\end{equation}
where $\omega_p$ is the electron plasma frequency. Figure~\ref{fig:analytic-absorption} compares Raytrax with these expressions for a ray launched along the major radius of a large-aspect-ratio tokamak with $B \propto 1/R$, for which $L_B = R_0$. At low temperature Raytrax reproduces both to about 10\textsuperscript{-3}. With increasing temperature it falls below them by the relativistic correction of order $T_e/m_e c^2$, which the closed forms neglect. It agrees with a fully relativistic reference, computed independently from the single-electron emissivity and Kirchhoff's law, to a relative RMS deviation of $8 \times 10^{ -6}$ between 0.03 and $10\,\mathrm{keV}$. At finite density, the O1 optical depth follows the refractive-index factor $(1 - X)^{1/2}$, with $X = \omega_p^2/\omega^2$, up to $X = 0.9$.

Finally, all comparisons with Travis were performed for a single equilibrium and with Travis release 13.3.1. Later releases include changes to the absorption calculation, so a comparison with them can give different results.

\section{Performance}\label{sec:performance}

On CPU (4 cores on a 2nd-gen Intel Xeon Scalable at 2.8GHz), tracing a ray takes $3.8\,\mathrm{ms}$ (median; 5th to 95th percentile 3.4 to $4.3\,\mathrm{ms}$) for the rays of the absorption validation. The pre-computation of the magnetic configuration takes a few seconds and has to be done once per equilibrium. The first call additionally includes the JIT compilation, which takes about $6\,\mathrm{s}$ for the ray tracing and $20\,\mathrm{s}$ for its gradient. It has to be repeated only when the sizes of the input arrays change, e.g. for a different grid resolution, but not for new beam or plasma parameters or for a new equilibrium on a grid of the same size. With JAX's persistent compilation cache, later sessions reduce this to the time JAX needs to trace the Python functions, about $1.7\,\mathrm{s}$ and $7\,\mathrm{s}$, respectively.

A gradient, here of the deposition centroid of a $140\,\mathrm{GHz}$ X2 ray with respect to the launch direction, costs about six times as much as the forward calculation. Since it is computed with reverse-mode AD, this factor does not grow with the number of input parameters, which is the main advantage over finite differences in optimization. Many rays can be traced at once with \texttt{jax.vmap}, which reduces the time per ray to $2\,\mathrm{ms}$ for a batch of 256 rays launched from the same antenna, compared with $4\,\mathrm{ms}$ for one of them traced alone. Running batches of rays on a GPU (Nvidia T4) results in $0.6\,\mathrm{ms}$ per ray for a batch of 1024 rays.

\section{Conclusions}\label{sec:conclusions}

Raytrax is a new ECRH ray tracing code implemented in Python and JAX. It computes ray trajectories in the cold plasma approximation, the absorption coefficient with the fully relativistic dielectric tensor, and the resulting radial power deposition profile, following the physics approach of Travis. The cold plasma Hamiltonian follows both reflection at the plasma-frequency layer and the continuation of an overdense X wave through a fold, with the mode specified once at launch. As all parts of the calculation that depend on the beam and plasma parameters are JIT-compiled and differentiable, Raytrax can be used directly within gradient-based optimization workflows.

The comparison with Travis for the W7-X standard configuration shows close agreement of the ray trajectories, with a median RMS distance of about $0.3\,\mathrm{mm}$, of the absorbed power, with median relative errors below 2 \%, and of the deposition location, with a median difference of $\langle\rho\rangle$ of at most 0.003 for all four combinations of mode and harmonic. With identical inputs along the same ray, the median deviation of the optical depths of the two codes is about 1 \% or less; the remaining deviations are due to small differences of the trajectories and of the interpolated equilibrium.

To make Raytrax applicable to a wider range of problems, we plan to extend its beam model, its physics coverage, and its supported inputs. The beam is currently represented by a single ray, which is a good approximation only for narrow beams with small divergence; a representation by a bundle of rays or a Gaussian beam model would lift this restriction. Further planned extensions include a numerically robust power flux based on the weakly relativistic tensor, a weakly relativistic dielectric tensor for tracing, electron cyclotron current drive (ECCD), electron cyclotron emission (ECE), and support for further equilibrium formats. The validation will be extended to other magnetic configurations and devices.

\appendix
\section{Cold plasma ray Hamiltonian}\label{sec:appendix}

The local dispersion relation follows from Maxwell's equations for a plane wave,
\begin{equation}
\boldsymbol{\mathsf D}\cdot\boldsymbol E=0,\qquad
\boldsymbol{\mathsf D}=\boldsymbol{\varepsilon}_r+
\boldsymbol n\boldsymbol n^{\mathsf T}-n^2\mathsf I ,
\end{equation}
where $\boldsymbol{\varepsilon}_r$ is the cold plasma dielectric tensor and $\boldsymbol n=c\boldsymbol k/\omega$. A nonzero electric field requires $\det\boldsymbol{\mathsf D}=0$. At a regular point of this surface, one eigenvalue of the wave matrix vanishes and its eigenvector gives the wave polarization. Either that eigenvalue or the full determinant can serve as a local ray Hamiltonian: the other two eigenvalues supply a smooth, nonzero factor, which only rescales the parameter along the ray \citep{tokman2000}.

In vacuum both transverse eigenvalues equal $1 -n^2$. Their product gives the determinant a double zero, $\det\boldsymbol{\mathsf D}=(1 -n^2)^2$, so its gradient vanishes at $n=1$. Hamilton's equations would then give $d\boldsymbol r/dt=0$ even for a freely propagating vacuum ray. We therefore use a Hamiltonian with a simple vacuum zero, $\mathcal H_{\rm vac}=n^2 -1$. As the ray enters the plasma, the Hamiltonian must also reproduce the first-order change in the refractive index of the selected O or X mode with density.

A familiar way to meet both requirements is to solve the dispersion relation for the perpendicular component $n_\perp$ of the refractive index vector at the ray's local $n_\parallel=\boldsymbol n\cdot\boldsymbol B/B$ \citep{marushchenko2014travis}. Write $X=\omega_p^2/\omega^2$ and $Y=2\pi f_c/\omega$, where $f_c$ is the electron cyclotron frequency. The cold dispersion relation is quadratic in $n_\perp^2=n^2 -n_\parallel^2$. We clear the cyclotron pole of the cold determinant by writing $\widetilde D=(1 -Y^2)\det\boldsymbol{\mathsf D}$. At $Y=1$ we evaluate the resulting polynomial, whose leading coefficient reduces to $-X$. At finite density its zeros therefore still select the allowed perpendicular indices. The factorization is
\begin{equation}
\label{eq:quadratic}
\begin{aligned}
\widetilde D
 &=a(n_\perp^2-N_{\perp,+}^2)(n_\perp^2-N_{\perp,-}^2),\\
N_{\perp,\pm}^2
 &=\frac{-b\pm XY\sqrt g}{2a}.
\end{aligned}
\end{equation}
Here $a=1 -Y^2 -X$, $m=Y^2(1 -n_\parallel^2)$, $b=X(2 -2X -m) -2a(1 -n_\parallel^2)$, and $g=Y^2(1 -n_\parallel^2)^2+4n_\parallel^2(1 -X)$. Near vacuum the upper sign selects the O mode and the lower sign the X mode; we label them by $\sigma=+1$ and $\sigma= -1$, respectively. Both roots tend to $1 -n_\parallel^2$ as $X\to0$. Thus the single-root Hamiltonian $\mathcal H^{\rm root}_\sigma=n_\perp^2 -N_{\perp,\sigma}^2$ has the desired vacuum limit and retains the density dependence of the launch mode.

A fixed choice of root is sufficient only as long as the ray remains on that root. An oblique X wave can encounter a fold of the dispersion surface, where $g=0$ and the two values of $N_\perp^2$ coincide. After the fold, the ray continues on the same smooth dispersion surface and follows the opposite sign of the square root in (\ref{eq:quadratic}). A tracer using explicit roots must switch signs at the fold or switch to a different form of the Hamiltonian. Appendix~B follows an X ray through two such turns.

\begin{figure}[!htbp]
\centering
\includegraphics[width=1\linewidth]{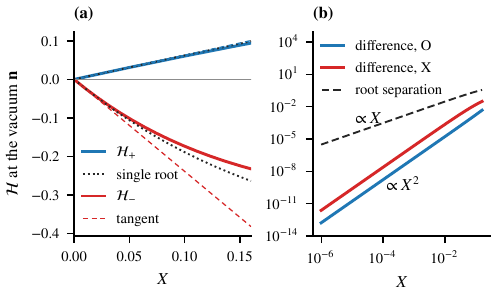}
\caption[]{Plasma-side limit at a fixed vacuum wave vector, $n_\parallel^2=n_\perp^2=0.5$ and $Y=1.29$. (a) The normalized determinant (solid) and the single-root Hamiltonian (dotted) have the same tangent at zero density (dashed) for each launch polarization. (b) Their difference is of order $X^2$, while the splitting of the two perpendicular indices squared is of order $X$.}
\label{fig:hamiltonian-edge}
\end{figure}

The proposed Hamiltonian combines the vacuum normalization of the single-root form with the continuation through a fold provided by the full determinant. Starting from the selected root, we multiply and divide by the factor associated with the opposite root. Using (\ref{eq:quadratic}) gives
\begin{equation}
\begin{aligned}
\mathcal H^{\rm root}_\sigma
 &=\frac{\widetilde D}{a(n_\perp^2-N_{\perp,-\sigma}^2)}\\
 &=\frac{2\widetilde D}{2a n_\perp^2+b+\sigma XY\sqrt g}.
\end{aligned}
\end{equation}
At the fold the opposite-root factor also vanishes. We therefore modify the denominator alone, evaluating $g$ at a reference density instead of the local one, at the local $Y$ and $n_\parallel$. With zero as the reference density this gives
\begin{equation}
\label{eq:hamiltonian}
\begin{aligned}
\mathcal H_\sigma
 &=\frac{2\widetilde D}{2a n_\perp^2+b+\sigma XY\sqrt{g_0}},\\
g_0 &=Y^2(1-n_\parallel^2)^2+4n_\parallel^2 .
\end{aligned}
\end{equation}
In vacuum (\ref{eq:hamiltonian}) reduces to $\mathcal H_\sigma=n^2 -1$ after cancellation of the common vacuum factor. Since $g_0 -g=4n_\parallel^2X$ and the radical already carries a factor $X$, the change in the denominator is of order $X^2$ at the plasma edge. The first-order density slope of the selected single-root Hamiltonian is therefore preserved (Figure~\ref{fig:hamiltonian-edge}a). At the fold the denominator is $\sigma XY\sqrt{g_0}\ne0$, so the normalized determinant follows the wave through the turn with the launch sign $\sigma$ held fixed.

Zero is the simplest reference density, but not the only admissible one; see the end of this appendix.

For numerical evaluation near vacuum, where $\eta=n^2 -1$ is small, we use the equivalent expression
\begin{equation}
\mathcal H_\sigma=
\frac{a\eta^2+X\eta(2-2X-m)+X^2(1-X)}
{a\eta+X(1-X-m/2+\sigma Y\sqrt{g_0}/2)} .
\end{equation}
This avoids cancellation between order-one terms near vacuum.

Since $\mathcal H_\sigma$ vanishes on both roots, it distinguishes the launch modes only while its residual on the numerical ray is small compared with the root separation $|N_{\perp,+}^2 -N_{\perp, -}^2|=XY\sqrt g/|a|$, which vanishes at the plasma edge (Figure~\ref{fig:hamiltonian-edge}b). Raytrax therefore launches the ray exactly on $n^2=1$ and includes the change in $\mathcal H_\sigma$ across each step, i.e. the frequency detuning $\delta\omega/\omega$ of the step, in the error estimate of the step-size control. To ensure this condition everywhere, $g_0$ in the denominator of (\ref{eq:hamiltonian}) can be replaced by the value of $g$ at the density $\min(X,X_*)$, where $X_*<1$ is a small value chosen from the requested numerical accuracy, as the density above which the separation of the two roots is large compared with the residual of the numerical ray. In this case $\mathcal H_\sigma$ is identical to $\mathcal H^{\rm root}_\sigma$ for $X\le X_*$, and the vacuum limit, edge slope and continuation through the fold are unchanged.

\section{Reflection at a cutoff and at a fold}\label{sec:appendix-cases}

The O-mode cutoff and the X-mode fold illustrate why Raytrax uses the normalized determinant, integrates in the Hamiltonian parameter, and monitors the dispersion error at each step. Both rays are launched near the midplane of a circular tokamak with major radius $R_0=3\,\mathrm m$, minor radius $1\,\mathrm m$, toroidal field $B_\phi=B_0R_0/R$, safety factor $q=1+2\rho^2$, and density $n_e\propto1 -\rho^2$, where $\rho=r/(1\,\mathrm m)$. We compare the default integration settings with relative and absolute tolerances tightened to 10\textsuperscript{-7} and 10\textsuperscript{-9} and a maximum step in arc length of $4\,\mathrm{mm}$.

\begin{figure}[!htbp]
\centering
\includegraphics[width=1\linewidth]{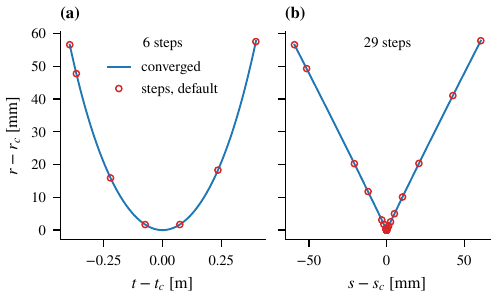}
\caption[]{O-mode ray within $6\,\mathrm{cm}$ of the cutoff on either side of the reflection. Both calculations use $\mathcal H_+$, the same Runge-Kutta pair and the same tolerances. (a) Steps in the Hamiltonian parameter $t$. (b) Steps in arc length $s$. Here 17 of the 29 steps fall within $1\,\mathrm{mm}$ of the cutoff.}
\label{fig:o-reflection}
\end{figure}

\textbf{O-mode reflection.} A ray turns radially where its group velocity is tangent to a flux surface. For the O ray shown in Figure~\ref{fig:o-reflection}, the turn occurs at the plasma-frequency cutoff ($X=1$). This $140\,\mathrm{GHz}$ ray is launched from $R=4.3\,\mathrm m$ in the midplane, $20^\circ$ toroidally from the major radius and $1.18^\circ$ upwards, an angle chosen such that the ray reaches the cutoff, with $B_0=2.5\,\mathrm T$ and $n_e(0)=3.5\times10^{20}\,\mathrm m^{ -3}$. There $n_\perp\to0$ at finite $n_\parallel$, and the limiting wave is a longitudinal electron plasma oscillation with $\omega=\omega_p$ and $\boldsymbol E\parallel\boldsymbol B$.

At this cutoff the full group velocity vanishes, while the density gradient continues to change the wave vector. The reversing component of $\boldsymbol n_\perp$ crosses zero linearly in the Hamiltonian parameter $t -t_c$, and the radial displacement is quadratic. Thus a step in $t$ can carry the ray through the turn. In arc length, $ds/dt\propto|t -t_c|$, so $|d\boldsymbol n/ds|\propto|s -s_c|^{ -1/2}$. Figure~\ref{fig:o-reflection} shows the numerical consequence for the same Hamiltonian. Within $6\,\mathrm{cm}$ of the cutoff on either side, the integrator takes 6 steps in $t$ and 29 in $s$, as the singular derivative forces shorter arc-length steps near the turn. With the Hamiltonian $n^2 -N_{\rm AH}^2$ and arc-length stepping of earlier Raytrax versions, where $N_{\rm AH}^2$ is the Appleton-Hartree refractive index as a function of the angle between $\boldsymbol n$ and $\boldsymbol B$, this ray returns to vacuum with $|\boldsymbol n|=1.10$ instead of 1 at both tolerances.

\textbf{High-field-side X1 propagation.} For launch from vacuum on either side of the fundamental cyclotron resonance, the incident O wave follows $N_{\perp,+}^2$ of (\ref{eq:quadratic}). Its first cutoff lies at the lower of $X=1$ and $X_L=(1+Y)(1 -n_\parallel^2)$. The incident X wave follows $N_{\perp, -}^2$. For launch from the low-field side ($Y<1$), the R cutoff at $X_R=(1 -Y)(1 -n_\parallel^2)$ limits its access to the resonance.

On the high-field side ($Y>1$), the incident X wave can reach $X_L$ without encountering an R cutoff. Whether it reflects there depends on which root of (\ref{eq:quadratic}) vanishes. If $n_\parallel^2<Y/(2+Y)$ at $X_L$, the incident X wave reaches $n_\perp=0$ and reflects. If $n_\parallel^2>Y/(2+Y)$, it is the \textit{other} root that vanishes, and the incident X wave crosses $X_L$ with finite $n_\perp$ and continues towards higher density. The other root is negative between $X=1$ and $X=X_L$ and becomes positive again beyond both layers. In this high-density region both roots are positive until they coincide at the fold, where $g=0$ gives
\begin{equation}
X_{\rm fold}=1+\frac{Y^2(1-n_\parallel^2)^2}{4n_\parallel^2}.
\end{equation}

\noindent{}At this turning point the X-mode solution continues smoothly from $N_{\perp, -}^2$ onto $N_{\perp,+}^2$.

\begin{figure*}[!htbp]
\centering
\includegraphics[width=1\linewidth]{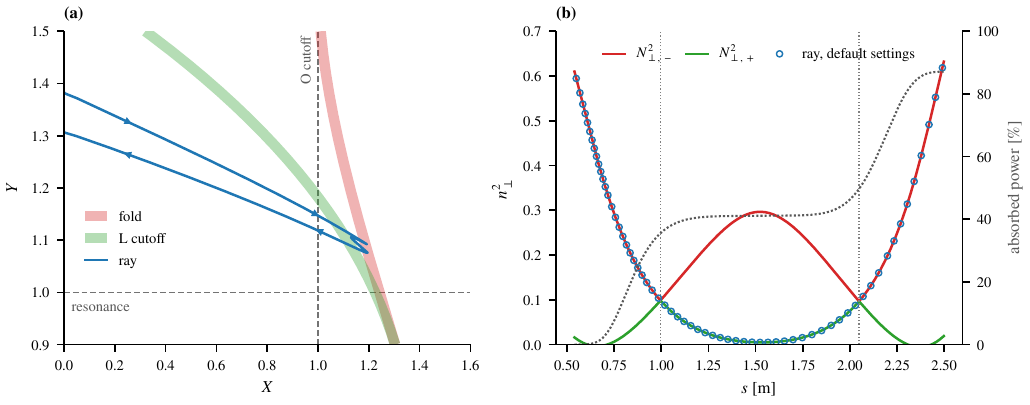}
\caption[]{X1 launched from the high-field side at $70\,\mathrm{GHz}$: (a) the ray in the $(X, Y)$ plane (arrows give the direction of propagation) with the fold and the L cutoff (bands); the bands are drawn for $n_\parallel = 0.62\,Y$, which follows from the conservation of the toroidal component $R\,n_\varphi$ and neglects the poloidal field; dashed lines mark the cyclotron resonance $Y = 1$ and the O-mode cutoff $X = 1$, (b) both roots at the local $X$, $Y$, $n_\parallel$ of the ray (lines), $n_\perp^2$ at the accepted steps of the default settings (circles) and the absorbed power (dotted, right axis); vertical lines mark the two folds.}
\label{fig:fold}
\end{figure*}

Indeed, Figure~\ref{fig:fold} follows a $70\,\mathrm{GHz}$ X wave launched from $R=1.95\,\mathrm{m}$ at a toroidal angle of $62^\circ$ to the radial direction, with $B_0=2.29\,\mathrm{T}$, $n_e(0)=0.93\times10^{20}\,\mathrm{m}^{ -3}$ ($X=1.53$ on axis), and $T_e=1.2(1 -\rho^2)\,\mathrm{keV}$. On its inward leg the ray crosses $X_L\simeq1.105$ and reaches its maximum density at the first fold, $X_{\max}\simeq1.19$. It continues towards lower density on $N_{\perp,+}^2$ and turns radially again before reaching the local L cutoff. At the second fold it returns to $N_{\perp, -}^2$ and propagates back to vacuum.

Figure~\ref{fig:fold}(a) shows the X-mode trajectory in the $(X,Y)$ plane. Panel (b) shows the two changes of root along that same ray. At each fold the two values of $N_\perp^2$ coincide, but only one eigenvalue of the wave matrix vanishes. The polarization therefore continues smoothly through the turn. An analogous transition between the whistler and magnetized plasma branches is shown in Fig. 7 of Aleynikov and Breizman \citep{aleynikov2015}. In the present case the folds are separated toroidally by $1.03\,\mathrm{m}$. The poloidal field carries the ray $17\,\mathrm{cm}$ downwards between them, so the second fold occurs at a different field strength ($Y=1.076$). Of the launched power, 36 \% is absorbed before the first fold, 14 \% between the folds, and 38 \% after the second (Figure~\ref{fig:fold}(b)).

\section*{Acknowledgments}
Raytrax was started as a software project at Proxima Fusion. D.S. thanks Proxima Fusion, especially Jorrit Lion, for releasing the proprietary code that was expanded into the first public release of Raytrax under the MIT license and thanks Enrico Guiraud for supporting this process and for his review of the code before its release. The work at Proxima Fusion was supported by the German Federal Ministry of Research, Technology and Space (BMFTR) under grant FPP-MC (13F1001B).

We thank Elijah Bakaleynik, Charles Norton, and Zuhal Karadavut for their contributions to the Raytrax code.

\bibliographystyle{unsrtnat}
\bibliography{main.bib}

\end{document}